\documentclass{article}

\usepackage{PRIMEarxiv}

\usepackage[utf8]{inputenc} 
\usepackage[T1]{fontenc}    
\usepackage{hyperref}       
\usepackage{url}            
\usepackage{booktabs}       
\usepackage{amsmath,amssymb,amsfonts}
\usepackage{nicefrac}       
\usepackage{microtype}      
\usepackage{fancyhdr}       
\usepackage{graphicx}       
\usepackage[title]{appendix}

\title{Mech-JEPA: Predicting instead of training\\physics-constrained models that describe\\the mechanics of materials}

\author{
  Marius Tacke$^{1,*}$, Matthias Busch$^{2}$, Kian Abdolazizi$^{2}$, Roland Aydin$^{2,3,4}$, Christian Cyron$^{1,2,*}$ \\[1ex]
  $^{1}$Helmholtz-Zentrum Hereon, Geesthacht, Germany \\
  $^{2}$Hamburg University of Technology, Hamburg, Germany \\
  $^{3}$Saarland University, Saarbr\"ucken, Germany \\
  $^{4}$German Center for Artificial Intelligence, Kaiserslautern, Germany \\[1ex]
  $^{*}$\texttt{marius.tacke@hereon.de}, \texttt{christian.cyron@hereon.de} \\
}

\begin{document}
\maketitle

\begin{abstract}
While machine learning at large moves towards ever more general models, machine learning in many physics-oriented research fields has specialized into comparatively small models. One example is constitutive modeling, the modeling of the mechanical behavior of materials. Here, constitutive artificial neural networks (CANNs) build physical knowledge directly into their architecture, so that a few dozen weights describe a material. The weights of a CANN can therefore be read as a compact code of the mechanical behavior of a material. Joint-embedding predictive architectures (JEPAs) predict codes of this kind, which they call embeddings: vectors into which an encoder condenses whatever input it is given. In this work, we consider the weights of a physics-constrained CANN as a latent space and adapt JEPA to connect two very different modalities: from an image of the heterogeneous structure of a material, its pattern, JEPA predicts the weights of the CANN that describes this material. In such a material, phases with different properties, for example stiff inclusions in a soft matrix, are arranged in a pattern, and every new arrangement behaves differently and would otherwise need a model of its own. JEPA thus acts as a hypernetwork: the CANNs are never trained themselves but entirely predicted. We test our approach for simulated patterns from phase separation and for printed plates with a digit-shaped inclusion. The predicted CANNs are highly accurate, physically valid by construction and extrapolate well even to real experiments, where they reproduce the measured forces almost as well as a simulation of the plate itself. To our knowledge, a complete constitutive model has not been predicted from an image of the structure before, and JEPA has not been used to predict the weights of a model at all.
\end{abstract}

\section{Introduction}\label{sec:introduction}

\begin{figure}[t]
\centering
\includegraphics[width=\textwidth]{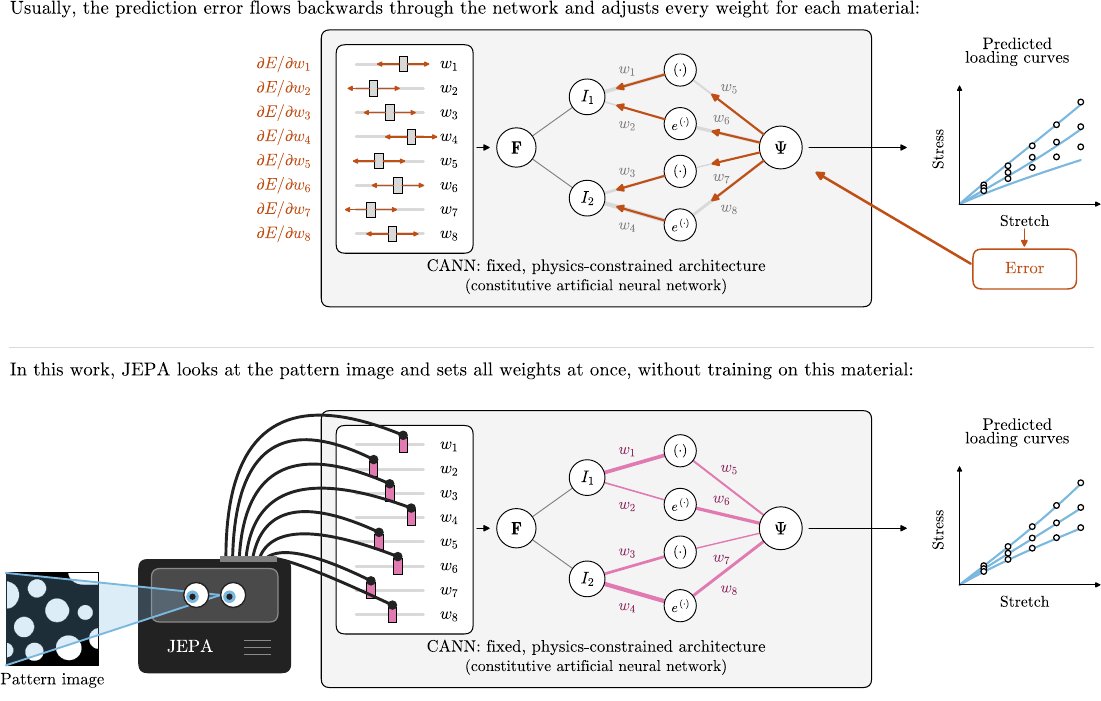}
\caption{Material models from pattern images, without training for each material. Upper row: usually, the weights of a constitutive artificial neural network (CANN) are trained for each material. The error between the predicted loading curves and the data of this material is propagated backwards through the network. Lower row: in this work, a joint-embedding predictive architecture (JEPA) predicts all weights of the CANN from an image of the pattern of the material, so the CANN itself is never trained. Both rows show the CANN in a simplified form.}\label{fig:graphical_abstract}
\end{figure}

Machine learning is currently dominated by general-purpose models that grow ever larger and are trained on ever more data \cite{kaplan2020scaling,brown2020language,bommasani2021opportunities}. Many physics-oriented research fields have taken the opposite path and developed specialized models, in which the knowledge of the field is built into the model instead of being learned from data \cite{karniadakis2021physics,raissi2017physics}. What is built in differs from field to field. Interatomic potentials do not change when the atoms are rotated, shifted or renumbered \cite{behler2007generalized,schutt2017schnet,batzner20223}, and networks for particle collisions do not depend on the order and the number of the particles \cite{komiske2019energy}. A turbulence model does not depend on the orientation of the coordinate frame \cite{ling2016reynolds}. A model of atmospheric convection conserves mass and energy by construction \cite{beucler2021enforcing}, and networks that learn the Hamiltonian or the Lagrangian of a dynamical system conserve its energy \cite{greydanus2019hamiltonian,cranmer2019lagrangian}. Networks that represent quantum wave functions respect the symmetries of the lattice \cite{carleo2017solving} or the antisymmetry that electrons require \cite{pfau2020ab,hermann2020deep}. Where a law is built into the architecture, the model cannot violate it. In addition, such models often need comparatively few parameters and little data \cite{batzner20223}.

Constitutive modeling, which describes how a material responds to deformation with stress, has taken the same path. Constitutive artificial neural networks (CANNs) build continuum mechanics into the architecture of a neural network \cite{linka2021constitutive}. Instead of predicting the stress directly, a CANN represents the strain energy as a function of invariants of the deformation, and the stress follows as the derivative of this energy. By construction, the model is thus thermodynamically consistent, independent of the observer and in line with the symmetry of the material \cite{linka2021constitutive,as2022mechanics,linka2023new,masi2021thermodynamics}. Convex architectures \cite{amos2017input} additionally make the energy polyconvex and thereby the material stable \cite{klein2022polyconvex,tac2022data,linden2023neural,ball1976convexity,schroder2003invariant}. As a consequence, a few dozen weights and the stress--strain curves of a few standard experiments suffice to describe a material \cite{linka2023new,pierre2023principal}. CANNs have since been extended to further material symmetries \cite{kalina2025neural} and to inelastic behavior \cite{holthusen2024theory,abdolazizi2024viscoelastic,rosenkranz2024viscoelasticty,flaschel2025convex}, trained on measured displacement fields instead of stresses \cite{flaschel2021unsupervised,thakolkaran2022nn,knipper2027automatic}, equipped with uncertainty estimates \cite{anton2026uncertainty}, and designed by large language models \cite{tacke2025constitutive,tacke2026llm,tacke2026llms,tacke2026agentic}. All these models are material-specific, however: each is fitted to the data of one material and describes, at best, closely related materials as well \cite{mabileau2027learning}. To let one model cover different materials, Linka et al.~\cite{linka2021constitutive} introduced a feature vector as additional input, which holds a few global parameters of the material such as the stiffness and shape of inclusions. Similar inputs describe the manufacturing process \cite{klein2023parametrized,klein2025neural} or the composition \cite{yang2026mixture}.

Yet the mechanical behavior of a heterogeneous material is shaped by its structure in all its detail and not by a few global quantities. Computational homogenization computes the behavior by simulating a representative part of the structure, which is accurate but costly \cite{geers2010multi,liu2016self}. Machine learning has therefore been used to predict the mechanical behavior directly from a description of the structure, without such a simulation. Many works predict effective properties such as the stiffness, either from statistics of the structure \cite{niezgoda2013novel,gupta2015structure,brandel2026machine} or directly from its image \cite{cecen2018material,yang2018deep,rao2020three,eidel2021deep,lejeune2020exploring,whitman2025machine,wu2026constructing}. Others predict the response to one given loading as a stress--strain curve or a full field \cite{yang2020prediction,sun2020predicting,mohammadzadeh2021predicting}. Closer to a material model are networks that receive the deformation as a second input and can thus be asked about any loading \cite{pitz2024neural,zhou2025vit,le2015computational,vlassis2020geometric}. Wei and Chen \cite{wei2024foundation,wei2025efficient} start from the image. They pretrain a masked autoencoder on images of composites or polycrystals alone and then train it to predict the parameters of a deep material network \cite{liu2019deep}, which had before been obtained from a few structural parameters only \cite{li2024micromechanics}.

The weights of a neural network do not have to be found by training. They can also be the output of a second network, an idea that goes back to Schmidhuber~\cite{schmidhuber1992learning} and is known today as hypernetworks \cite{ha2016hypernetworks,chauhan2024brief}. The hypernetwork adapts to each task, so the network it produces can stay small. Entire networks have since been generated that work without having been trained themselves \cite{knyazev2021parameter,zhmoginov2022hypertransformer,schurholt2022hyper,peebles2022learning,wang2024neural}. In language models, weight updates can likewise be computed directly instead of being trained, to correct a piece of knowledge \cite{decao2021editing,mitchell2022fast,meng2022locating} or to adapt the model to a new task \cite{charakorn2025text,liang2025drag}. Recently, frontier language models were reported to write and edit the weights of networks directly \cite{takehi2026sparks}, which is currently under debate \cite{srivastava2026extinguishing}. In physics-oriented fields, hypernetworks produce networks that solve a differential equation for given parameters \cite{belbute2021hyperpinn,cho2023hypernetwork,bischof2025hypino}. In constitutive modeling, they predict the weights of a constitutive network from the position in a heterogeneous specimen \cite{tacc2026fully}, from parameters of the microstructure \cite{storm2026microstructure} and from the design of a truss lattice \cite{zheng2024hypercan}. In the same spirit, the terms of a CANN have been weighted by a network that receives the water content of the material \cite{boes2026mechanics} or its measured displacement fields and reaction forces \cite{flaschel2027neural}.

Stepping back, many physics-oriented fields have turned to specialized machine learning models such as CANNs, which are constitutive models, each fitted to one material. In heterogeneous materials, several phases are arranged in a pattern, and the mechanical behavior changes with this pattern. Here, a new CANN would be needed for every pattern. Hypernetworks have addressed similar tasks, as they predict the weights of a constitutive network from a few parameters or a design, but none of them builds the model from an image of the structure itself. What would be needed for that is a hypernetwork that understands such images. This task led us to joint-embedding predictive architectures (JEPAs). JEPAs were proposed by LeCun~\cite{lecun2022path} and first realized for images by Assran et al.~\cite{assran2023self}. Their core idea rests on embeddings, the compact descriptions into which an encoder condenses an input. During training, parts of an input are hidden, and the network predicts the embedding of these parts instead of the hidden data itself. In this way, the encoder learns from unlabeled data what matters about an input. Since then, the idea has been carried to video, where it supports prediction and planning \cite{bardes2024revisiting,assran2025vjepa}, and to further modalities such as audio, graphs and language \cite{fei2024ajepa,saito2024point,skenderi2023graph,huang2025llm,chen2025vl}. The physical sciences have adopted it for particle collisions \cite{bardhan2025hep}, for molecules, polymers and crystals \cite{piccoli2025joint,rottach2026mol,petersen2026atom,liu2026crys}, and for physical fields and time series \cite{gallagher2026toward,kulkarni2026djepa,nie2026phys}. For such fields, predicting embeddings was found to recover the governing physical parameters better than predicting pixels \cite{qu2026representation}.

In this work, we consider the weights of a physics-constrained CANN as a latent space and adapt JEPA to predict them. From the image of a pattern alone, we obtain a complete constitutive model of a heterogeneous material, without any fitting to this material. The predicted CANNs are accurate for patterns that were not seen in training and for a loading path that is never used for any training, and they are physically valid by construction. We show this on simulated patterns from phase separation and on printed plates with a digit-shaped inclusion, including real experiments. To our knowledge, a complete constitutive model has not been predicted from an image of the structure before, and JEPA has not been used to predict the weights of a model at all.

\section{Methods}\label{sec:methods}

\subsection{Pretraining JEPA}\label{sec:methods:pretraining}

\begin{figure}[tp]
\centering
\includegraphics[width=\textwidth]{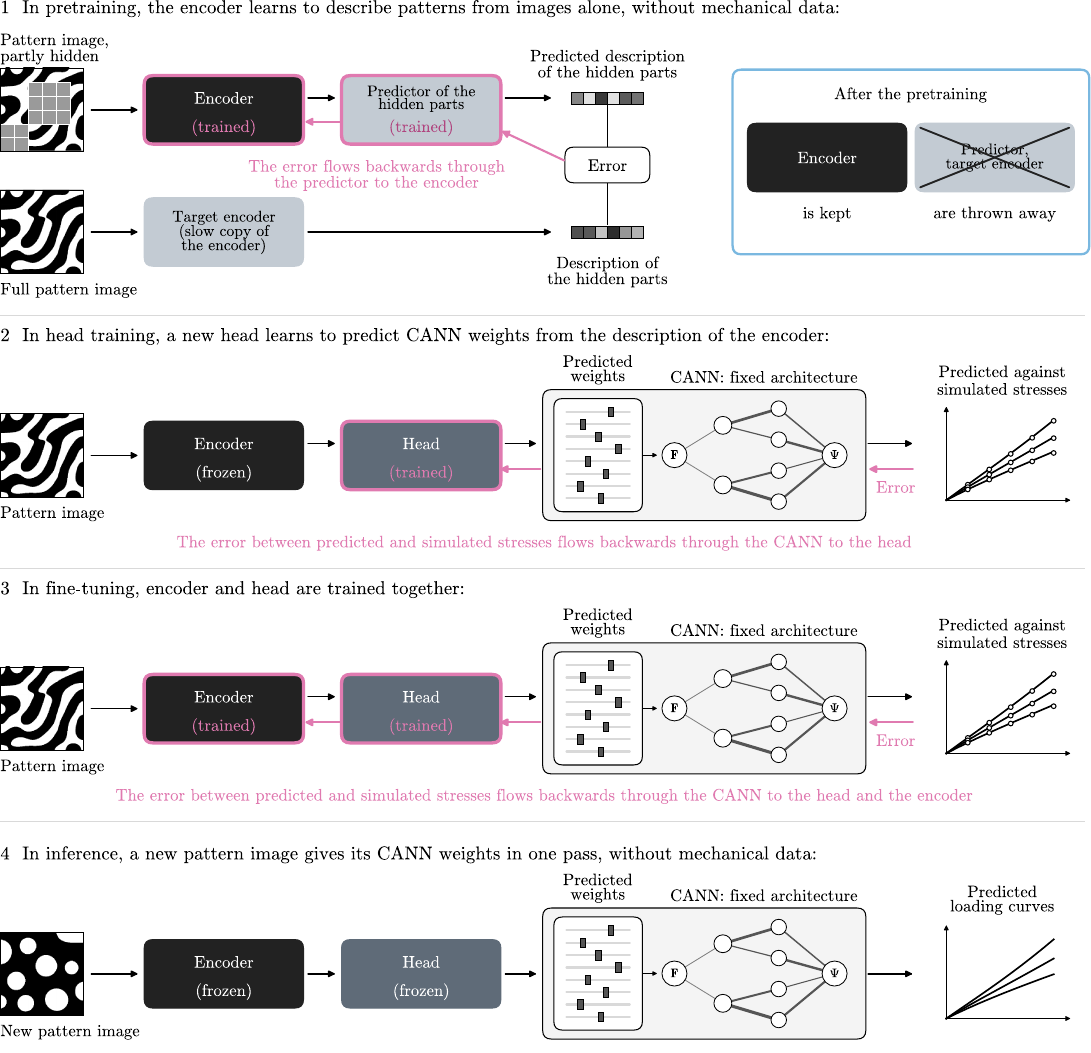}
\caption{The four stages from pretraining to inference. The encoder of the joint-embedding predictive architecture (JEPA) is first pretrained on pattern images alone. Then a new head, and finally encoder and head together, are trained to predict the weights of a constitutive artificial neural network (CANN), with the error on the stresses flowing backwards through the CANN. Pink marks what is trained in a stage and the error that flows backwards. The pretraining in stage~1 is the standard JEPA, whereas its adaptation to predicting CANNs in stages~2 to~4 is our contribution.}\label{fig:training_stages}
\end{figure}

The core idea of a joint-embedding predictive architecture (JEPA) is to make predictions in an embedding space instead of the data space \cite{lecun2022path,assran2023self}. An encoder turns an input, in our case an image, into an embedding, a compact description of this input in numbers. In a JEPA, not only the input of a prediction is an embedding but also its output: the model predicts the embedding of its target and not the target itself. For images, the classical argument is that one does not need to predict every pixel to understand what an image shows, so that an embedding can leave out the details that are irrelevant \cite{lecun2022path,assran2023self}.

Such an embedding space is not given but has to be learned, and a common technique to learn it is masking: parts of an image are hidden, and they have to be predicted from the parts that remain visible. We follow the JEPA for images by Assran et al. \cite{assran2023self} (Fig.~\ref{fig:training_stages}, stage 1). The image is cut into patches, and four blocks of patches, each covering 15 to 20\,\% of the image, are hidden. The encoder embeds the patches that remain visible. A second encoder, the target encoder, is a copy of the first, so that both map into the same embedding space. From the full image, it provides the embeddings of the hidden blocks as targets. A small network, the predictor, then has to predict these targets from the embeddings of the visible patches, and the error between prediction and target trains the encoder and the predictor. The target encoder is not trained by this error. Its weights only follow those of the encoder slowly, as a moving average, which keeps the two from agreeing on the trivial solution of giving every image the same embedding \cite{assran2023self}.

As one of our baselines, we use a masked autoencoder (MAE) \cite{he2022masked}, which relies on masking as well but predicts in the space of the data. Here 80\,\% of the patches are hidden at random, the encoder embeds the visible ones, and a decoder has to reconstruct the pixels of the hidden patches. The MAE is thus an alternative way of pretraining, which shows us whether predicting in an embedding space makes a difference for our task.

In both cases, predicting the hidden parts is not the actual goal. It is a task that is hard enough to force the encoder to build informative embeddings, and it needs nothing but the images themselves: no labels and, in our case, no mechanical simulations. This is why such a pretraining is called self-supervised. After the pretraining, we therefore keep only the encoder. The predictor and the target encoder of the JEPA and the decoder of the MAE are discarded.

For both JEPA and MAE, the encoder is a vision transformer \cite{dosovitskiy2021image} with twelve layers and about 9.5 million parameters, which reads an image of $224 \times 224$ pixels as $14 \times 14$ patches. We pretrain it from scratch for 40 epochs on the pattern images of the respective dataset (Section~\ref{sec:methods:datasets}), and we repeat every pretraining with three random seeds.

\subsection{CANN architectures}\label{sec:methods:canns}

Ultimately, we want to test whether the embeddings of the encoders describe a pattern so well that its mechanical behavior can be predicted from them alone. We therefore place a small network, the head, on top of the encoder. It maps the embeddings of a pattern to the weights of a constitutive artificial neural network (CANN) \cite{linka2021constitutive,linka2023new}, which then describes the mechanical behavior of this pattern. A CANN fulfills a set of physical constraints by its very architecture, no matter which weights are predicted for it.

We present the two datasets in detail in Section~\ref{sec:methods:datasets}. Here we only characterize them briefly in terms of continuum mechanics, to explain why we chose a different CANN for each of them: The first dataset consists of patterns from phase separation simulations, in which a soft and a stiff phase form stripes or spots. Both phases are hyperelastic and compressible, and the patterns are loaded under plane strain up to strains of 50\,\%. Depending on the pattern, their effective behavior ranges from nearly isotropic for spots to clearly anisotropic for stripes.

\begin{figure}[t]
\centering
\includegraphics[width=\textwidth]{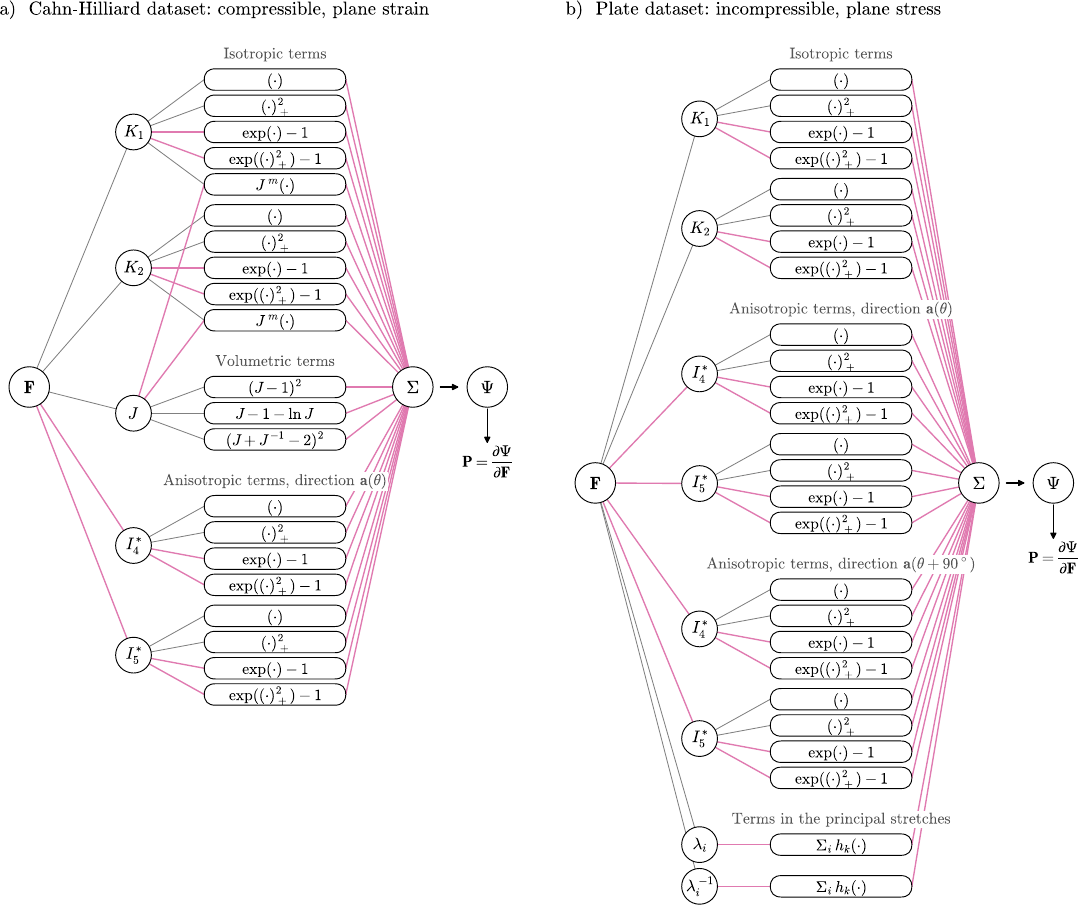}
\caption{Architectures of the two constitutive artificial neural networks (CANNs): panel~a) for the Cahn-Hilliard dataset with 37 parameters, panel~b) for the plate dataset with 46 parameters. From the deformation gradient $\mathbf{F}$ follow invariants and principal stretches, a fixed set of terms acts on them, and their weighted sum is the strain energy $\Psi$, whose derivative is the stress $\mathbf{P}$. Every pink connection carries numbers that the head predicts from the pattern image: the weights $w$ into the sum, the exponents $b$ into the exponential terms, the power $m$ from $J$ into the terms coupled to the volume change, the sharpness $k$ into the terms on the principal stretches, and the direction and the couplings into the anisotropic invariants $I_4^{*}$ and $I_5^{*}$. Everything in black is fixed.}\label{fig:cann_architectures}
\end{figure}

We model this behavior with a compressible CANN under plane strain ($F_{33} = 1$) with 37 parameters (Fig.~\ref{fig:cann_architectures}, panel~a). The input is the deformation gradient $\mathbf{F}$, from which follows the right Cauchy-Green tensor $\mathbf{C} = \mathbf{F}^{\mathrm{T}}\mathbf{F}$. The CANN does not work with $\mathbf{C}$ itself but with its invariants. For the isotropic part of the response, these are
\begin{gather}
I_1 = \mathrm{tr}\,\mathbf{C}, \qquad I_2 = \mathrm{tr}\left(\mathrm{cof}\,\mathbf{C}\right), \qquad J = \det\mathbf{F}, \\
K_1 = J^{-2/3} I_1 - 3, \qquad K_2 = \left(J^{-4/3} I_2\right)^{3/2} - 3^{3/2},
\end{gather}
where $K_1$ and $K_2$ are the forms proposed by Hartmann and Neff \cite{hartmann2003polyconvexity}. For the anisotropic part, the CANN has one direction $\mathbf{a}(\theta)$ in the plane. Its two invariants are modified before they are used further,
\begin{gather}
I_4 = \mathbf{a}\cdot\mathbf{C}\,\mathbf{a}, \qquad I_5 = \mathbf{a}\cdot\mathrm{cof}\,\mathbf{C}\,\mathbf{a}, \\
I_4^{*} = J^{-n_4} \left[\kappa_4 I_1 + (1 - 3\kappa_4)\, I_4\right] - 1, \qquad I_5^{*} = J^{-n_5} \left[\kappa_5 I_2 + (1 - 3\kappa_5)\, I_5\right] - 1.
\end{gather}
Here $I_5$ replaces the classical fifth invariant $\mathbf{a}\cdot\mathbf{C}^2\mathbf{a}$, which is not polyconvex \cite{schroder2003invariant}. The dispersions $0 \le \kappa_4, \kappa_5 \le 1/3$ \cite{gasser2006hyperelastic} let the CANN move continuously between an isotropic and a fully directional response, and the volume couplings $0 \le n_4, n_5 \le 1$ set how strongly the anisotropic part reacts to a change in volume. One direction suffices: under plane strain, $I_4$ is the squared stretch along $\mathbf{a}$ and $I_5$ the squared stretch perpendicular to it in the plane. The invariants then pass through a library of terms that follows Linka and Kuhl \cite{linka2023new}. The form of these terms is given by the architecture and is the same for every pattern; only their weights and exponents are predicted. The terms form an isotropic, an anisotropic and a volumetric part of the strain energy,
\begin{gather}
\begin{split}
\Psi_{\mathrm{iso}} = \sum_{i=1}^{2} \Big[ & w_{i1} K_i + w_{i2} \langle K_i \rangle^2 + w_{i3} \left(e^{b_{i1} K_i} - 1\right) \\
& + w_{i4} \left(e^{b_{i2} \langle K_i \rangle^2} - 1\right) + w_{i5}\, J^{m_i} K_i \Big],
\end{split} \\
\Psi_{\mathrm{ani}} = \sum_{j=4}^{5} \left[ w_{j1} I_j^{*} + w_{j2} \langle I_j^{*} \rangle^2 + w_{j3} \left(e^{b_{j1} I_j^{*}} - 1\right) + w_{j4} \left(e^{b_{j2} \langle I_j^{*} \rangle^2} - 1\right) \right], \\
\Psi_{\mathrm{vol}} = v_1 (J-1)^2 + v_2 (J - 1 - \ln J) + v_3 \left(J + J^{-1} - 2\right)^2,
\end{gather}
with $\langle x \rangle = \max(x, 0)$. Each of the two isotropic invariants carries five terms: a linear and a quadratic term, two exponential terms, and a term that is coupled to the volume change, with $0 \le m_1 \le 2/3$ and $0 \le m_2 \le 1$ \cite{mcculloch2026discovering}. Each of the two anisotropic invariants carries the first four of these terms, with weights and exponents of their own. The three volumetric terms describe the response to a change in volume.

The weighted sum of all terms is the strain energy, and the output of the CANN, the stress, is the derivative of this energy with respect to the deformation gradient,
\begin{equation}
\Psi = \Psi_{\mathrm{iso}} + \Psi_{\mathrm{ani}} + \Psi_{\mathrm{vol}} + \Psi_{0}, \qquad \mathbf{P} = \frac{\partial\Psi}{\partial\mathbf{F}}.
\end{equation}
The last part of the strain energy, $\Psi_{0}$, collects correction terms that shift energy and stress such that both vanish in the undeformed state \cite{linden2023neural}. 

The second dataset consists of thin plates, in which a stiffer inclusion in the shape of a digit is embedded in a soft matrix. Both materials are rubber-like, and we treat them as hyperelastic and incompressible. Since the plates are only 2\,mm thick, they are loaded under plane stress, up to stretches of 1.20. 

We model this behavior with a perfectly incompressible CANN under plane stress with 46 parameters (Fig.~\ref{fig:cann_architectures}, panel~b), following Knipper et al. \cite{knipper2027automatic}. It keeps the structure of the first CANN: invariants of $\mathbf{C}$, a strain energy that is a weighted sum of terms from a library, the stress as its derivative, and the shift that makes energy and stress vanish in the undeformed state. It differs in three respects. First, the deformation gradient now consists of an in-plane part $\hat{\mathbf{F}}$ and the thickness stretch $\lambda_3$, which is not free but follows from incompressibility. The strain energy thus depends on the in-plane part alone, and the in-plane stress $\hat{\mathbf{P}}$ is its derivative,
\begin{equation}
\mathbf{F} = \begin{pmatrix} \hat{\mathbf{F}} & \mathbf{0} \\ \mathbf{0}^{\mathrm{T}} & \lambda_3 \end{pmatrix}, \qquad \lambda_3 = \frac{1}{\det\hat{\mathbf{F}}}, \qquad \hat{\mathbf{P}} = \frac{\partial\,\Psi\!\left(\hat{\mathbf{F}}, \lambda_3(\hat{\mathbf{F}})\right)}{\partial\hat{\mathbf{F}}},
\end{equation}
which fixes the pressure by the condition $P_{33} = 0$. Because of this incompressibility, the volume cannot change, so that everything that describes a change in volume drops out: the volumetric part, the terms coupled to the volume change and both volume couplings. The isotropic invariants reduce to $K_1 = I_1 - 3$ and $K_2 = I_2^{3/2} - 3^{3/2}$ and carry four terms each. Second, the anisotropic part has two perpendicular directions, $\mathbf{a}(\theta)$ and $\mathbf{a}(\theta + 90^\circ)$, which follow from one predicted angle and make the material law orthotropic. Each direction has its own four terms in $I_4^{*}$ and in $I_5^{*}$ and its own dispersions. The second direction is needed because the thickness changes: $I_5$ is then the squared stretch across $\mathbf{a}$ times $\lambda_3^2$ and no longer the in-plane stretch across $\mathbf{a}$ alone. Third, two further terms act on the three principal stretches $\lambda_i$ and on their inverses,
\begin{equation}
\Psi_{\lambda} = w_{\lambda 1} \sum_{i=1}^{3} h_{k_1}(\lambda_i) + w_{\lambda 2} \sum_{i=1}^{3} h_{k_2}\!\left(\lambda_i^{-1}\right), \qquad h_k(s) = \frac{\ln\!\left(1 + e^{k(s-1)}\right) - \ln 2}{k},
\end{equation}
where $h_k$ is a smooth hinge whose sharpness $k$ is predicted separately for the two terms, as $k_1$ and $k_2$, just like their weights $w_{\lambda 1}$ and $w_{\lambda 2}$. We introduce these principal-stretch terms \cite{pierre2023principal} because the plates soften when they are stretched along their axes: their strain energy grows more slowly than that of a neo-Hookean material, in tension but not in shear. The terms in the invariants cannot describe this, since all of them grow at least as fast as the neo-Hookean one, whereas a hinge grows only linearly with the stretch.

Both CANNs fulfill a set of physical constraints by construction \cite{linden2023neural}. First, the stress is the derivative of a strain energy, which makes the material law hyperelastic and thermodynamically consistent. Second, the strain energy depends on the deformation gradient only through invariants of $\mathbf{C}$ and through the principal stretches, which makes it objective: it does not change when the observer rotates. Together, these two properties also yield a symmetric Cauchy stress and thus the balance of angular momentum. Third, the invariants respect the symmetry of the material, which is transversely isotropic with one direction and orthotropic with two perpendicular ones. Fourth, energy and stress vanish in the undeformed state. Fifth, both CANNs satisfy the volumetric growth condition, so the material cannot be compressed to zero volume. Sixth, the strain energy of the first CANN is polyconvex \cite{ball1976convexity}. Polyconvexity implies ellipticity and thus guarantees a materially stable response \cite{klein2022polyconvex}. This last guarantee does not carry over to the second CANN: because of the terms in $I_5$, the reduction to plane stress is not polyconvex by construction. We therefore checked strong ellipticity numerically. For all fitted CANNs, it holds for every deformation that occurs in this study, along the loading paths as well as in the simulations of the real plates.

Everything described in this subsection builds on well-established concepts of constitutive modeling. The invariants, the terms and the constraints are taken from the literature, and we claim no novelty for the two CANN architectures. What is new in our approach is how their weights are obtained: they are not fitted to mechanical data of the material at hand, as is usual, but predicted entirely from its pattern image.

\subsection{Training JEPA to predict CANNs}\label{sec:methods:training}

It is precisely this prediction of the CANN weights that we describe now. From the self-supervised JEPA pretraining, we have obtained the encoder and discarded the predictor. Three further stages follow (Fig.~\ref{fig:training_stages}, stages 2 to 4).

We place a small fully connected neural network that we call the head on top of the encoder. Its input is the embedding of a pattern, for which we average the embeddings of all patches of the image, and its outputs are the parameters of the CANN of the respective dataset (Section~\ref{sec:methods:canns}). For the first CANN, these are 21 weights, 8 exponents, 2 powers, 2 dispersions, 2 volume couplings and 2 values for the direction, 37 parameters in total. For the second CANN, these are 26 weights, 12 exponents, 4 dispersions, 2 values for the sharpness and 2 values for the direction, 46 parameters in total. Most of these parameters are only admissible within a certain range, whereas the head predicts unconstrained values. We therefore map its outputs to the admissible ranges. A softplus function makes the weights, the exponents and the sharpness values non-negative, and a sigmoid function keeps $m$, $\kappa$ and $n$ within their bounds. We do not initialize the head randomly, as its first predictions would then be arbitrary CANN parameters that can lead to extreme stresses. Instead, we fit a CANN to each training pattern separately, as we also do for the test patterns to obtain one of our baselines, and initialize the head with the median of every parameter over these fits.

In the head training, the encoder is frozen and only the head is trained. For a training pattern, the encoder computes the embedding and the head predicts the CANN parameters. The CANN with these parameters then computes the stress $\mathbf{P}_{\mathrm{CANN}}$ and the strain energy $\Psi_{\mathrm{CANN}}$ along the training loading paths, and we compare them with the stress $\mathbf{P}_{\mathrm{sim}}$ and the strain energy $\Psi_{\mathrm{sim}}$ from the mechanical simulation of this pattern in the loss
\begin{equation}
\mathcal{L} = \frac{\left\| \mathbf{P}_{\mathrm{CANN}} - \mathbf{P}_{\mathrm{sim}} \right\|^2}{s_P^2} + \frac{1}{2}\, \frac{\left( \Psi_{\mathrm{CANN}} - \Psi_{\mathrm{sim}} \right)^2}{s_\Psi^2},
\end{equation}
averaged over the load steps, the training loading paths and the patterns of a batch. The scales $s_P$ and $s_\Psi$ make the two terms dimensionless and comparable in size: $s_P$ is the root mean square of the stress over all training data, and $s_\Psi$ is $s_P$ times the root mean square of the deformation $\|\mathbf{F} - \mathbf{I}\|$. This error flows backwards through the CANN to the head and changes the weights of the head. In the fine-tuning that follows, the encoder is no longer frozen: encoder and head are trained together in the same way, so that the encoder can adapt its embeddings to what matters mechanically. In both stages, we evaluate the error on the validation patterns at regular intervals and finally keep the state with the lowest error.

What is trained in both stages is the head and, in the fine-tuning, the encoder. The CANNs themselves are never trained and never fitted. The head, in turn, is never told which parameters would be right for a pattern. It only learns from whether the stresses and strain energies that result from its prediction are right.

In inference, a new pattern image passes through the trained models once. The encoder turns the image into its embedding, the head turns the embedding into the weights of a CANN, and this CANN predicts the stress for any deformation gradient, also along loading paths that never occurred in the training. No mechanical data of the new pattern are needed, and nothing is trained or fitted.

\subsection{Datasets}\label{sec:methods:datasets}

\subsubsection{The mechanical MNIST Cahn-Hilliard patterns}

\begin{figure}[b]
\centering
\includegraphics[width=\textwidth]{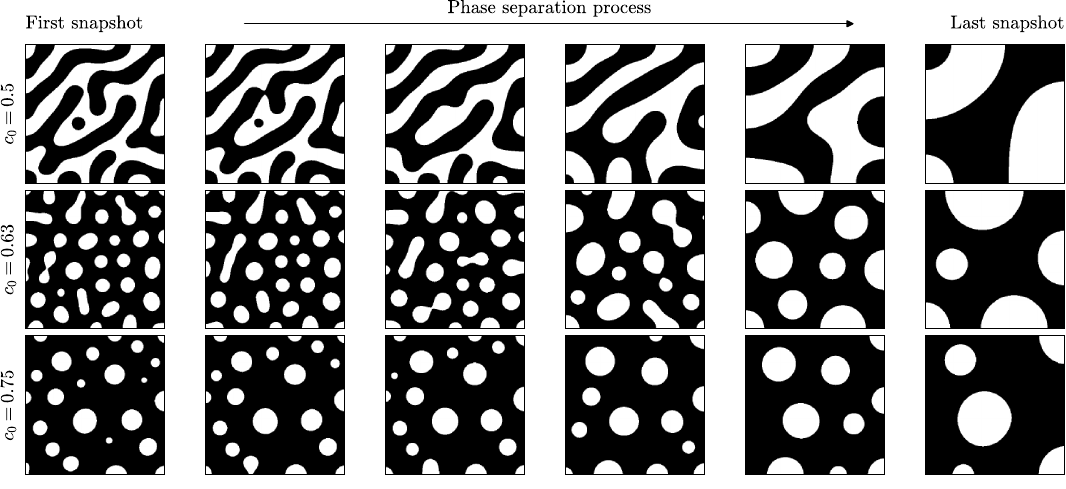}
\caption{Microstructures of the mechanical MNIST Cahn-Hilliard dataset as the encoders see them (white: stiff phase, black: soft phase). Each row shows six snapshots of one phase separation simulation, in which a binary mixture with initial concentration $c_0$ separates into two phases and the pattern coarsens. The dataset contains the three values of $c_0$ shown; $c_0 = 0.5$ leads to stripes, $c_0 = 0.63$ and $0.75$ to spots.}\label{fig:ch_microstructures}
\end{figure}

Our first dataset is the mechanical MNIST Cahn-Hilliard dataset by Kobeissi and Lejeune \cite{kobeissi2022enhancing,kobeissi2022dataset,lejeune2020mechanical}, a large public benchmark of about 105{,}000 two-phase patterns, each paired with a mechanical simulation. The patterns come from the Cahn-Hilliard equation \cite{cahn1958free}, which describes how a mixture of two components separates into two phases over time \cite{lee2014physical,wu2021review}. Two properties of this equation shape the patterns. Mass is conserved, so the average concentration never changes, and the total energy can only decrease \cite{lee2014physical}. Since the interfaces between the phases cost energy \cite{cahn1958free}, the mixture removes them step by step: small features vanish while large ones grow, and the pattern gradually coarsens.

Every phase separation simulation starts from an almost uniform mixture, a constant concentration $c_0$ with small random noise on top. The authors ran 2{,}072 phase separation simulations on a unit square \cite{kobeissi2022enhancing}. The concentration $c_0$ takes one of three values and decides what the pattern looks like: $c_0 = 0.5$ leads to stripes, whereas $c_0 = 0.63$ and $c_0 = 0.75$ lead to spots (Fig.~\ref{fig:ch_microstructures}). Because each of them was saved at many points in time, the 2{,}072 phase separation simulations yield 105{,}427 patterns, about fifty each. Each pattern was then loaded in a separate mechanical simulation \cite{kobeissi2022enhancing}. Here the image becomes a square body whose two phases are two materials. Both follow the same compressible Neo-Hookean law, but one phase is ten times stiffer than the other. The load is applied through the edges, which all move outward by the same amount, so that the square is stretched equally in both directions. This equibiaxial stretch grows in steps up to 50\,\% of the side length, and at every step the mechanical simulation solves for the equilibrium of the body. For 614 patterns no mesh could be built, which leaves 104{,}813 mechanical simulations. The original dataset thus pairs each pattern with its response to equibiaxial stretch, the reaction forces on the edges and the displacement field at each load step.

A single loading path, however, is not enough to characterize the constitutive behavior of these two-phase materials, so we extended the dataset. We chose 1{,}035 of the 2{,}072 phase separation simulations, about a third for each value of $c_0$, and assigned 621 of them to training, 138 to validation and 276 to testing. Patterns from the same phase separation simulation resemble each other, which is why they always stay together in this split. Keeping all of them gives 52{,}281 patterns in total. For each of these patterns, we ran new finite element simulations along six loading paths. They build on the published FEniCS code of the original dataset \cite{kobeissi2022enhancing}: the material laws, the meshes, the quadratic triangular elements under plane strain and the Newton solver are unchanged, and only the boundary conditions are new. As a check, we first repeated the published equibiaxial simulation with its original boundary conditions on these meshes. For every pattern, the strain energy and the reaction forces agree with the published values to a relative error below $5 \times 10^{-6}$. Besides the equibiaxial stretch of the original dataset, the six loading paths comprise a stretch in $x$ and a stretch in $y$ with the other direction held fixed, simple shear in both directions, and a biaxial stretch that is twice as large in $x$ as in $y$. The last path is never used for any training, not even on the training patterns, and serves to test how well a model handles unseen loading. Unlike in the original dataset, the whole boundary of the square follows the prescribed average deformation, which makes shear possible. All paths grow in steps up to a strain of 50\,\%, and at every step we store the average deformation gradient, the volume-averaged first Piola-Kirchhoff stress and the change in strain energy. The extended dataset thus pairs each pattern with its response to six loading paths, given as stress and strain energy at each load step.

The three groups of phase separation simulations have strictly separate roles. The 621 training simulations provide the images and the mechanical simulations with which the head and the encoder are trained. The 138 validation simulations decide when a training stops and which settings we use, such as the size of the head. The 276 test simulations with their 13{,}949 patterns are used for nothing but the results in Section~\ref{sec:results}: neither their images nor their mechanical simulations enter the pretraining, the head training, the fine-tuning or any of these choices. This also holds for the pretraining, which needs images alone. For it we use the 83{,}878 patterns of 1{,}658 phase separation simulations, which include the training simulations but none of the validation and test simulations.

\subsubsection{The experimental mechanical MNIST plates}

Since we did not want to test our approach on simulated data alone, we looked for an experimental dataset that links the microstructure of a heterogeneous material to its macroscopic mechanical behavior, and found it in the experimental mechanical MNIST dataset \cite{rausch2025challenge}. Building on Lejeune's idea of reading the handwritten MNIST digits \cite{lecun1998gradient} as microstructural patterns of a material \cite{lejeune2020mechanical}, Rausch, Buganza Tepole, Fuhg and Sahli Costabal took the step from simulation to experiment: they printed the digits as real plates, tested them, and released the measurements as a public challenge with two tasks, predicting the response of a plate from its pattern and recovering the pattern from the response.

\begin{figure}[t]
\centering
\includegraphics[width=\textwidth]{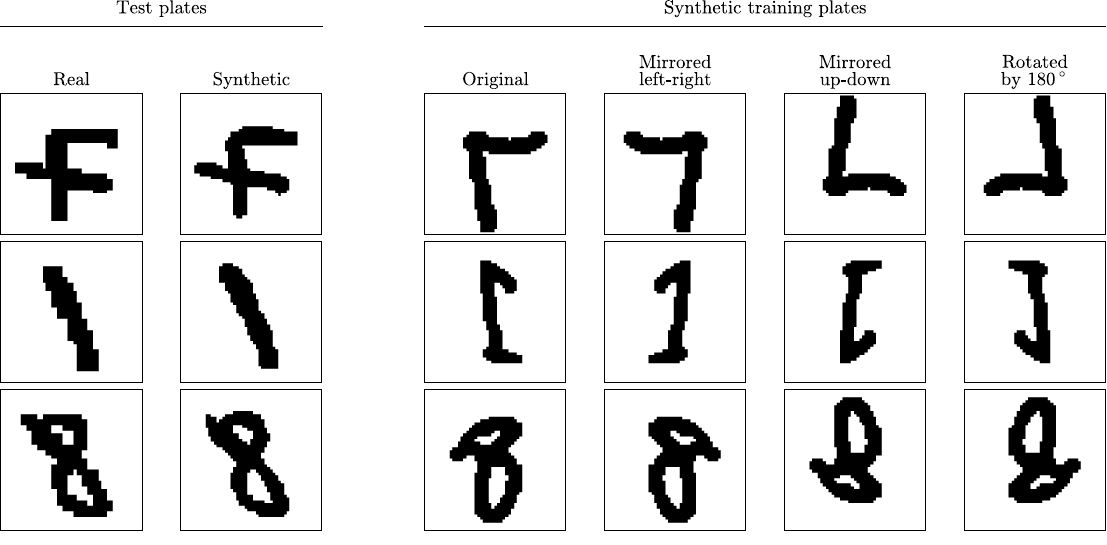}
\caption{Patterns of the plate dataset as the encoders see them (black: stiff inclusion, white: soft matrix). Left: three real plates that we use for testing, each next to a synthetic plate made from the same handwritten digit. Right: three synthetic training plates with digits of the same classes, each in its original version and in the three mirrored versions used for augmentation. Only the synthetic training plates are mirrored.}\label{fig:plate_patterns}
\end{figure}

The public part of the dataset contains 90 plates. Every plate measures $40 \times 40 \times 2$\,mm and consists of a soft matrix with a stiffer inclusion in the shape of a digit (Fig.~\ref{fig:plate_patterns}), printed in one piece on a multi-material 3D printer \cite{rausch2025challenge,tacc2026fully}. Five materials are used in total, combined into four pairings of inclusion and matrix. We use the two with the largest difference in stiffness: a high-contrast pairing, whose inclusion is about 15 times stiffer than the matrix, and a moderate-contrast pairing whose inclusion is about 5 times stiffer. Each plate was pulled in one direction until it failed, while the force and the displacement on a grid of up to $51 \times 51$ points were measured. The published data cover a pull of about 7.5\,mm. Looking closer, we found that the plates fall into two batches: the first 43 plates are about 20\,\% stiffer than the later ones. We therefore treat the two batches separately throughout. Combined with the two material pairings, this gives us four material sets.

For each material set, we fitted incompressible Ogden laws for matrix and inclusion to the measured displacements and forces of three real plates. These twelve plates are set aside. One further plate is excluded because its measured force curve is incomplete, and the remaining 33 serve only for testing. We rendered further MNIST digits so that they look like the patterns of the real plates (Fig.~\ref{fig:plate_patterns}), 1{,}200 for each material set: 800 for training, and 200 each for validation and testing. Since the real plates show the first 90 digits of the MNIST set, we excluded them. 

Each synthetic plate is simulated as a thin sheet of two incompressible materials under plane stress. The finite element mesh is a regular grid of $100 \times 100$ bilinear quadrilateral elements, twice as fine as the grid of measurement points on the real plates, and elements at the boundary of the digit get a mixture of the two material laws. The load is applied in steps of 0.025 in stretch, and each step is solved with Newton's method. As for the Cahn-Hilliard dataset, the whole boundary follows a prescribed average deformation. We use seven loading paths up to a stretch of 1.20: uniaxial tension in $x$ and in $y$, planar tension in $x$ and in $y$, equibiaxial tension, and simple shear in both directions. Uniaxial tension in $y$ comes closest to the real pulling test and is therefore never used for any training, not even on the training plates. At every step we store the average deformation gradient, the average first Piola-Kirchhoff stress and the strain energy of the plate. We simulated the real plates in the same way, using their own patterns. These simulated twins are not used for training. They let us separate two sources of error on the real plates: the error of the model itself, which already shows on the twin, and the gap between simulation and reality.

With 800 training plates per material set, the plate dataset is much smaller than the Cahn-Hilliard dataset with its about 31{,}000 training patterns. We enlarge it in two ways, neither of which needs a new simulation. For pretraining the encoders, which needs images alone, we rendered 59{,}000 digits of the MNIST training set in the same way. The 800 training plates are among these digits, but neither the digits for validation and testing nor those of the real plates. For the training with simulations, we mirror every training plate left-right, up-down or both (Fig.~\ref{fig:plate_patterns}), because the response of a mirrored plate is the mirrored response of the original. As for the first dataset, the roles are thus strictly separate: the training plates train the head and the encoder, the validation plates decide when a training stops and which settings we use, and the synthetic test plates and the real plates are used for nothing but the results in Section~\ref{sec:results}. 

\section{Results}\label{sec:results}

We present the results along five questions, each answered in one subsection.

\subsection{How accurately can a constitutive model be predicted from a pattern image alone?}\label{sec:results:accuracy}

\begin{figure}[tp]
\centering
\includegraphics[width=\textwidth]{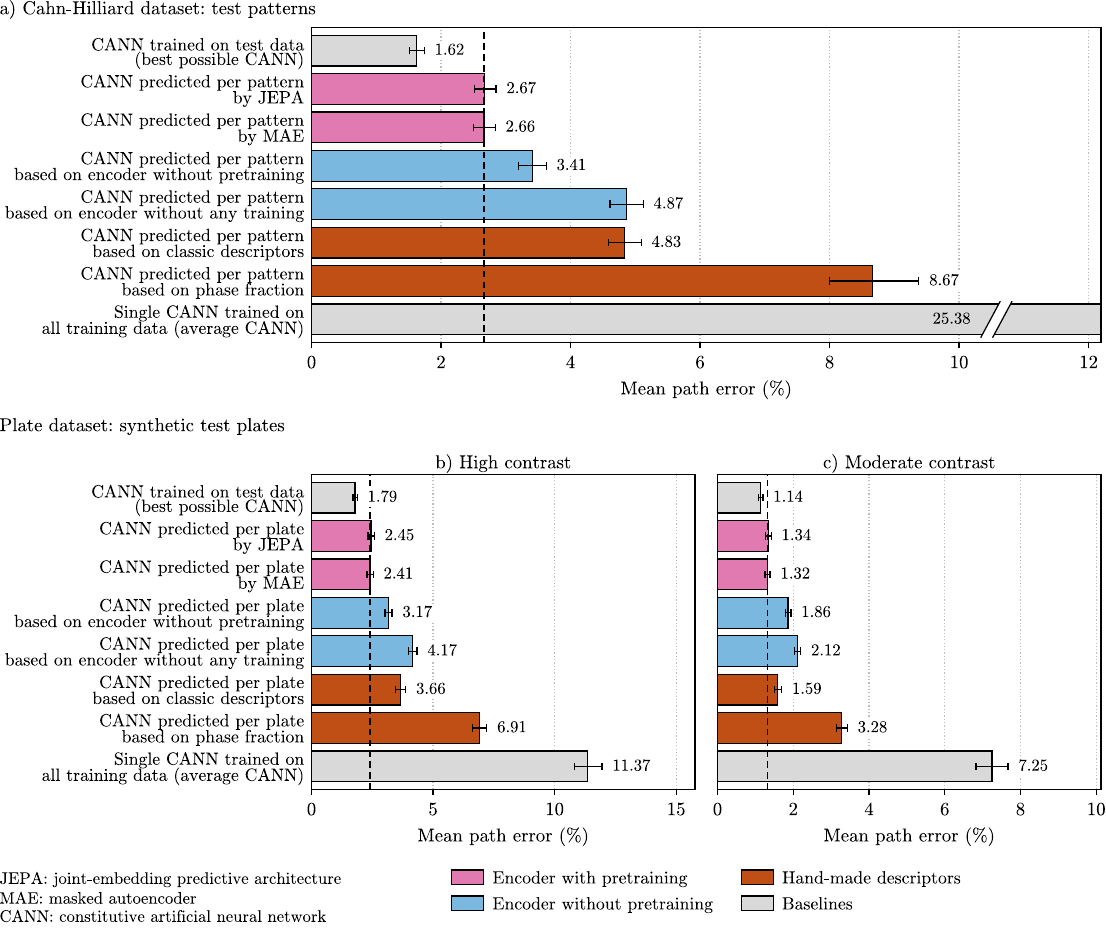}
\caption{Prediction error on the test data of both datasets for different descriptions of the pattern. The encoders, a joint-embedding predictive architecture (JEPA) and a masked autoencoder (MAE), predict the weights of a constitutive artificial neural network (CANN) from the pattern image alone. The error on a loading path is the largest difference between predicted and simulated stress, relative to the largest stress. Bars show its mean over all test patterns, with 95\,\% confidence intervals. The best possible CANN is trained on the data of each test pattern, whereas the predicted CANNs are tested on them.}\label{fig:descriptors}
\end{figure}

As we claim to provide constitutive models for materials on which they were never trained, the first question is how accurate these models can be. We therefore test them on new patterns whose mechanical behavior was never used for training; the JEPA that predicts them has only seen other patterns under the same loading conditions. For each loading path, we measure the largest difference between predicted and simulated stress relative to the largest stress \cite{linden2023neural}, and we average this error over the loading paths and over all test patterns. To put it into perspective, we compare our approach with a range of baselines (Fig.~\ref{fig:descriptors}).

Two baselines mark the ends of the scale. For the upper baseline, the best possible CANN, we train the CANN on the data of each test pattern separately, on the very loading paths on which it is then evaluated. This is not a fair rival of our approach, since it is trained on exactly the data that all other models have to predict. It rather shows the smallest error that the chosen architecture can reach on these loading paths, and with it the limit for every model that predicts the weights of this architecture. For the lower baseline, the average CANN, we fit a single CANN to all training patterns at once and use it for every test pattern.

Between these two ends lie the models that predict a CANN for each pattern. The approach we set out to test is the JEPA of Section~\ref{sec:methods}: its encoder is pretrained on pattern images and then trained together with a head to predict the weights of the CANN. As an alternative way of pretraining, we use a masked autoencoder (MAE) and otherwise treat it in the same way. Two further baselines isolate what the training of the encoder contributes. In the first, the encoder is not pretrained, so encoder and head start from random weights and are trained together on the mechanical data alone. In the second, the encoder is not trained at all: it keeps its random initial weights, and only the head is trained. Finally, we replace the encoder by classic descriptors made by hand that combine the phase fraction with the 30 leading principal components of the two-point correlation function of the pattern \cite{niezgoda2013novel,gupta2015structure}. The simplest descriptor is the phase fraction alone, the share of the pattern that one of the two phases takes up.

On the Cahn-Hilliard dataset, the test data are the 13,949 patterns of the 276 phase separation simulations set aside for testing, each loaded along the five loading paths that are also applied in training. On the plate dataset, the test data are the synthetic test plates, 200 for each of the four material sets, each loaded along the six loading paths that are also applied in training. We report the two batches of a material pairing together, which gives 400 test plates each for the high-contrast and the moderate-contrast pairing.

Three observations stand out in Figure~\ref{fig:descriptors}. First, JEPA and MAE are practically indistinguishable, and both come close to the upper baseline. On the Cahn-Hilliard dataset, JEPA reaches a mean path error of 2.67\,\% against 1.62\,\% for the upper baseline, and on the moderate-contrast plates the two lie only 0.2 percentage points apart. A CANN predicted from the image alone is thus almost as accurate as the same CANN fitted to the response of the pattern, which is the most this architecture can achieve on these loading paths.

Second, the accuracy depends on how the pattern is described, and the pretrained encoders describe it best. Without pretraining, the error of the same encoder is about a third higher, and without any training it is higher still. The classic descriptors do not reach the pretrained encoders on either dataset, and the phase fraction alone leaves errors about two and a half to three times as large. How much of each phase a pattern contains is clearly not enough; how the phases are arranged matters as well.

Third, the single CANN of the lower baseline is far worse than every model that looks at the pattern, with an error of about 25\,\% on the Cahn-Hilliard dataset. The patterns of a dataset thus differ so much in their mechanical behavior that no single model can describe them all. This also confirms that our approach does not owe its accuracy to predicting the same weights every time. It has to predict weights that are specific to each pattern.

\subsection{What do the predicted loading curves look like?}\label{sec:results:predictions}

\begin{figure}[b]
\centering
\includegraphics[width=\textwidth]{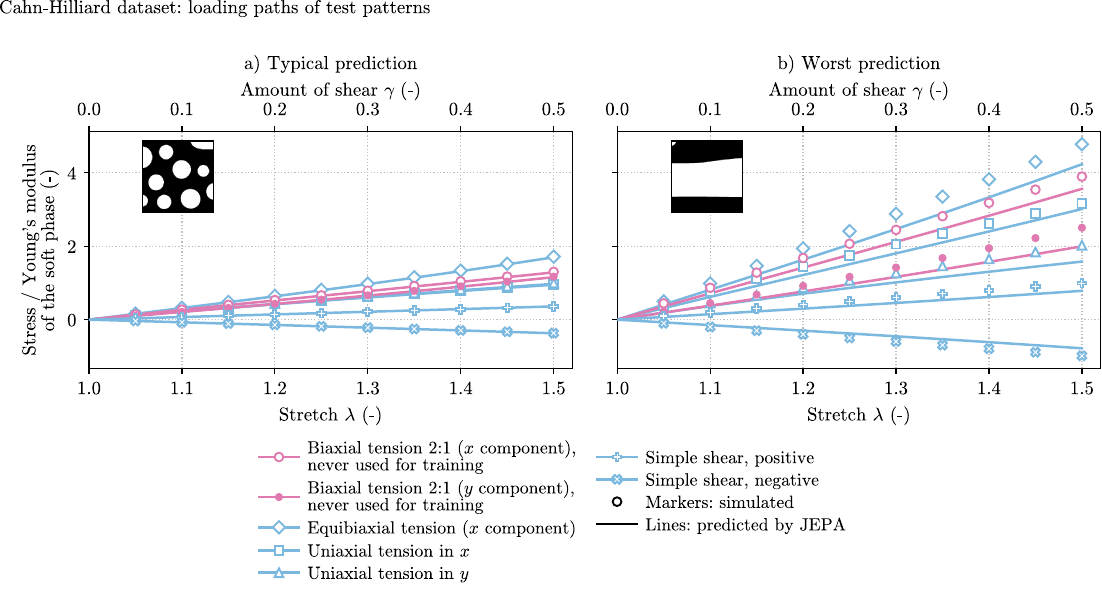}
\caption{Prediction of the loading paths of test patterns of the Cahn-Hilliard dataset from the pattern alone. A constitutive artificial neural network (CANN), whose weights are predicted by the joint-embedding predictive architecture (JEPA), gives the stress along every loading path. JEPA was trained on other patterns, with the five loading paths drawn in blue. The CANNs themselves are never trained at all: their weights come from JEPA and the pattern image alone. Biaxial tension 2:1, drawn in pink, was never used for any training. We show the prediction with the median error among the 13,949 test patterns and the prediction with the largest error, to illustrate the range of the prediction quality. For every path we plot the stress in the loading direction. For the held-out loading path, we plot both stress components. The stress is given relative to the Young's modulus of the soft phase, because the dataset has no physical units.}\label{fig:ch_predictions}
\end{figure}

\begin{figure}[t]
\centering
\includegraphics[width=\textwidth]{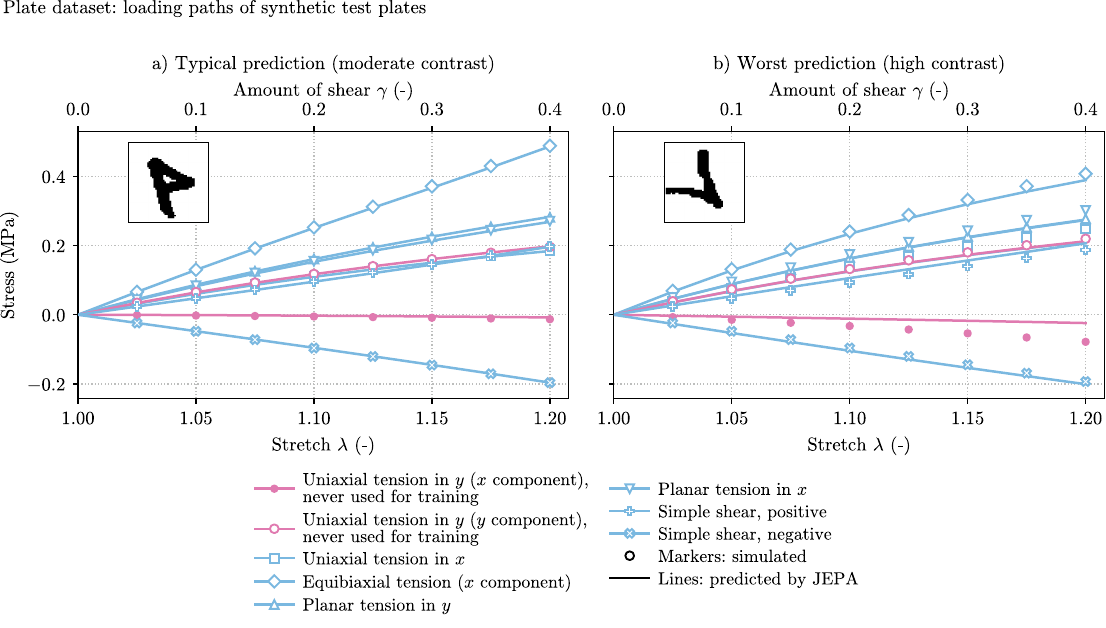}
\caption{Prediction of the loading paths of synthetic test plates of the plate dataset from the pattern alone. JEPA was trained to predict the CANNs with the six loading paths drawn in blue, and uniaxial tension in $y$, drawn in pink, was never used for any training. The two plates are those with the median and with the largest error among the 800 synthetic test plates.}\label{fig:plate_predictions}
\end{figure}

\begin{figure}[t]
\centering
\includegraphics[width=\textwidth]{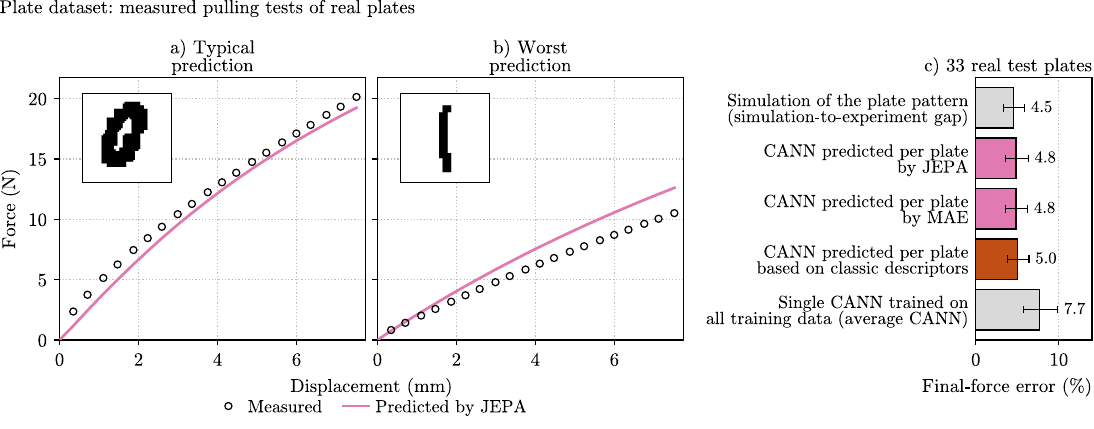}
\caption{Prediction of the measured pulling tests of the real plates from the pattern alone. All models were trained on synthetic plates only. They have never seen a real plate, and even on the synthetic plates they have never seen uniaxial tension in $y$, the loading path that comes closest to the pulling test. We compare the force measured in the experiment with the force from a simulation of the plate under the measured boundary displacements. For each constitutive artificial neural network (CANN), this is a simulation of a homogeneous plate with the CANN as its material law. For the upper grey bar in panel~c), it is a simulation of the plate pattern itself with the fitted material laws of matrix and inclusion, which shows how far simulation and experiment are apart. Panels~a) and~b) show the measured force and the force simulated with the CANN whose weights are predicted by the joint-embedding predictive architecture (JEPA). We show the prediction with the median error among the 33 real test plates in panel~a) and the prediction with the largest error in panel~b), to illustrate the range of the prediction quality. Panel~c) shows the error of the final force, as mean over the 33 real test plates with 95\,\% confidence intervals. For one plate the simulation with the CANNs predicted from the pattern did not converge, so it is left out of their means.}\label{fig:plate_real}
\end{figure}

The overall accuracy of the predicted CANNs is remarkably high, but a single number says little about what the predictions look like. To give an intuition of what the approach is capable of, we therefore show some of the predicted loading curves themselves. Figure~\ref{fig:ch_predictions} shows two test patterns of the Cahn-Hilliard dataset and Figure~\ref{fig:plate_predictions} two test plates of the plate dataset: in each case a typical prediction, which has the median error among all test patterns, and the worst prediction, which has the largest. In both figures, the loading paths that JEPA was trained on with other patterns are drawn in blue. Drawn in pink is the loading path that was never used for any training, not even on the training patterns.

On the Cahn-Hilliard dataset, the typical prediction follows the simulated stresses closely on all loading paths, including the unseen one (Fig.~\ref{fig:ch_predictions}, panel~a). This holds beyond the single example: over all test patterns, the mean error on the unseen path is 1.2\,\%, which is even lower than on the paths used for training, where the two shear paths are the hardest. In the worst prediction, a single stiff band crosses the whole pattern (Fig.~\ref{fig:ch_predictions}, panel~b). Here the predicted CANN underestimates some stresses, although it still orders the loading paths correctly.

The plate dataset gives the same picture. In the typical prediction, the predicted curves match the simulated stresses on all seven loading paths (Fig.~\ref{fig:plate_predictions}, panel~a). Over all synthetic test plates, the mean error on the unseen path is 3.8\,\% for the high-contrast pairing and 2.4\,\% for the moderate-contrast pairing, a bit higher than on the paths used for training. In the worst prediction, the stresses in loading direction are still met reasonably well on all paths. What the predicted CANN misses is the stress across the loading direction in uniaxial tension, which the figure shows for the unseen path (Fig.~\ref{fig:plate_predictions}, panel~b).

We chose the plate dataset because it contains real experiments. Figure~\ref{fig:plate_real} shows the measured pulling tests of real plates that are new to the models in every respect: all models were trained on synthetic plates only, and the pulling test comes closest to uniaxial tension in $y$, the loading path that was left out of the training. To predict a pulling test, we use the predicted CANN as the material law of a homogeneous plate, simulate this plate under the measured boundary displacements and compare the resulting force with the measured one. For the typical plate, the predicted force follows the measurement closely and ends 4.5\,\% away from the measured final force. For the worst plate, it misses the final force by 20\,\%.

The bar chart in panel~c) of Figure~\ref{fig:plate_real} puts these errors into context. The reference is here a simulation of the plate pattern itself, with the fitted material laws of matrix and inclusion. It misses the final force by 4.5\,\% on average, which is the gap between simulation and experiment and thus the limit for every model that was trained on simulations. With 4.8\,\%, JEPA and MAE come very close to this limit. To be fair, the classic descriptors are only slightly worse here. The single CANN, which is fitted to the synthetic training plates and ignores the pattern, is clearly worse with 7.7\,\%. This again shows that one model for all plates is not enough, and that the predicted CANNs are specific to each plate. If the first half of a measured curve is known, adapting the predicted CANN to it lowers the error further, to 2.7\,\% for JEPA.

\subsection{How quickly do the models learn from mechanical data?}\label{sec:results:learning}

\begin{figure}[tp]
\centering
\includegraphics[width=\textwidth]{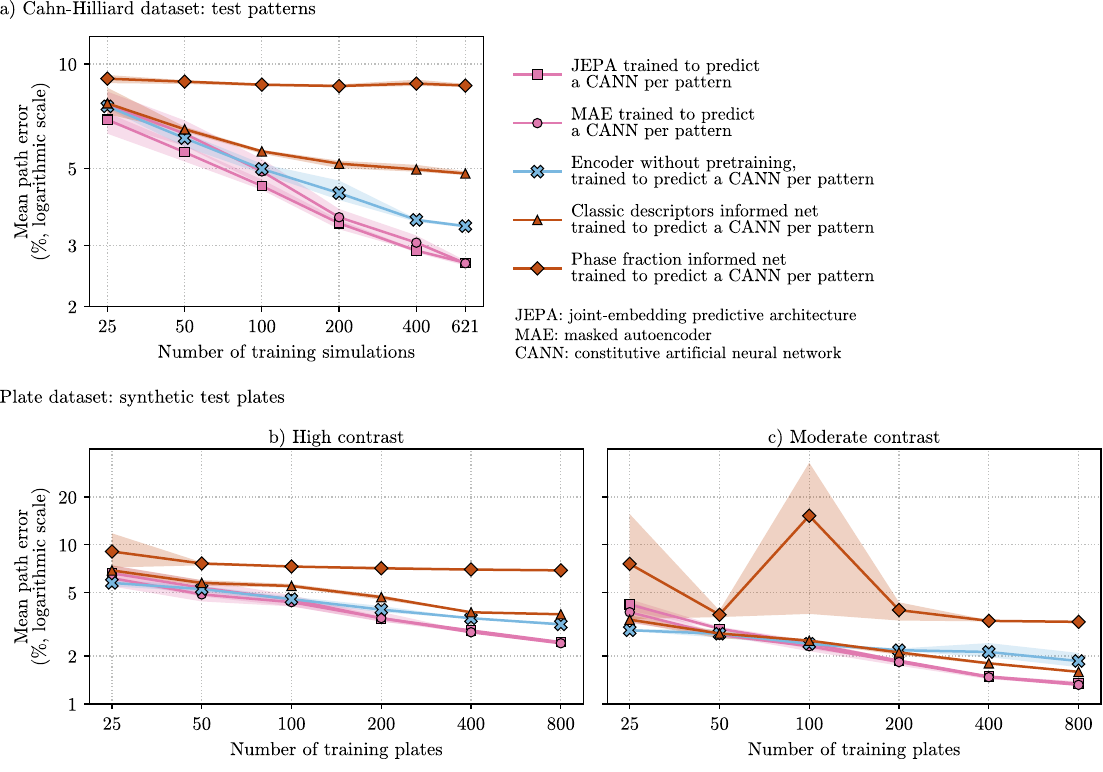}
\caption{Prediction error on the test data of both datasets for different amounts of training data. Shown is the mean path error on a logarithmic axis, over five loading paths and 13,949 test patterns for the Cahn-Hilliard dataset and over six loading paths and 400 synthetic test plates per material pairing for the plate dataset. For the smaller training sets, the training simulations or plates were drawn at random three times: the symbols mark the mean of the three draws and the bands their range, not a confidence interval. For the full training sets, the band is the range over three training runs. The wide band of the phase fraction in panel~c) stems from a few test plates with unusually large inclusions, on which this descriptor is sensitive to the training plates that were drawn.}\label{fig:learning_curve}
\end{figure}

An important question in practice is how much mechanical data an approach needs before it starts to work. We look into this by training every model again on smaller parts of the training data: on 25 to 400 phase separation simulations of the Cahn-Hilliard dataset, each of which contributes all of its patterns, and on 25 to 400 synthetic plates of the plate dataset. The test patterns and plates stay the same throughout. Figure~\ref{fig:learning_curve} shows the resulting error over the amount of training data. Note that both axes are logarithmic.

For each of the smaller training sets, with 25, 50, 100, 200 and 400 simulations or plates, we drew the training data at random three times, and all models were trained on the same three draws. For the full training sets of 621 simulations and 800 plates, where there is nothing to draw, we instead repeated the training three times with different random seeds. The bands in Figure~\ref{fig:learning_curve} therefore do not show a confidence interval but the range between the best and the worst of these three runs. This explains the large band of the phase fraction in panel~c) of Figure~\ref{fig:learning_curve}. A few test plates have unusually large inclusions, and whether the model informed by the phase fraction alone handles them depends on the plates that happened to be drawn for its training. With an unlucky draw, its error on these few plates becomes so large that it dominates the mean.

Across both datasets, JEPA and MAE are again practically indistinguishable: their bands overlap for almost every amount of training data. With only 25 to 50 training plates, the encoder without pretraining is as good as JEPA and MAE or even better, and for the moderate-contrast pairing the classic descriptors are as well. On the Cahn-Hilliard dataset, in contrast, JEPA is the most accurate model for every amount of training data. On the plates, the pretrained encoders take the lead from about 100 training plates on. One observation stands out: this lead grows with more data. JEPA and MAE keep improving steadily up to the full training sets, whereas the phase fraction alone hardly improves at all, and the classic descriptors and the encoder without pretraining gain less from additional data.

In short, as soon as more than a handful of training samples are available, JEPA and MAE give the lowest error for a given amount of mechanical data, and no other model gains as much from each further sample. JEPA and MAE are therefore not only the most accurate approaches but, beyond the very smallest training sets, also the ones that use mechanical data most efficiently.

\subsection{Are the predicted models physically meaningful beyond the loading paths they were trained to predict?}\label{sec:results:physics}

\begin{figure}[t]
\centering
\includegraphics[width=\textwidth]{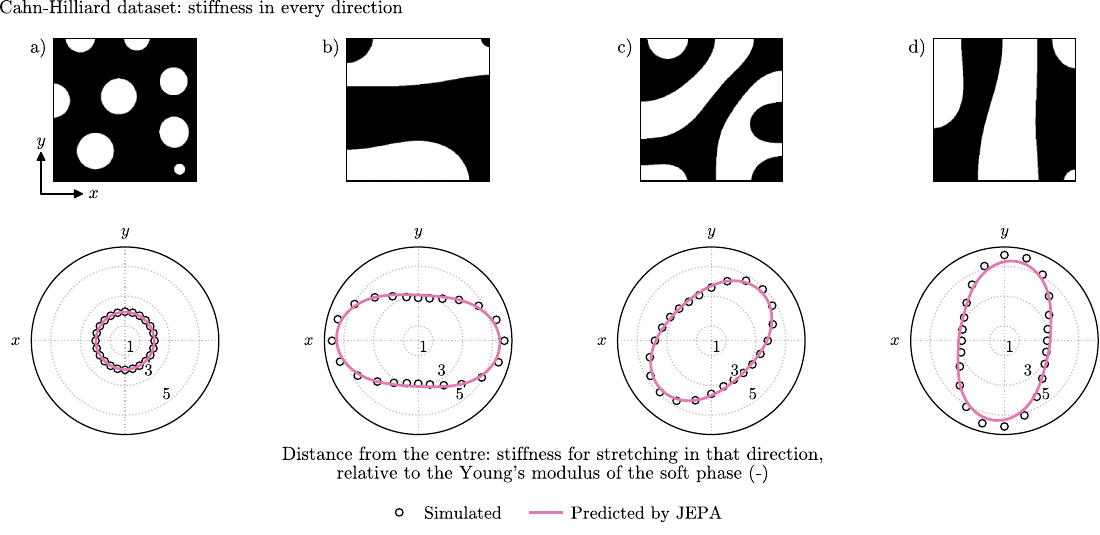}
\caption{Direction-dependent stiffness of four test patterns of the Cahn-Hilliard dataset, derived from the predicted material model. Only the joint-embedding predictive architecture (JEPA) is trained, on other patterns and on the stresses along five loading paths. The constitutive artificial neural networks (CANNs) are never trained at all: their weights are entirely predicted by JEPA. Because the physical constraints are built into the architecture of the CANN, every predicted CANN is not only accurate on the loading paths but also a physically valid material model. We derive the stiffness at small strains from the strain energy of the predicted CANN and compare it with the stiffness from the mechanical simulations. In each polar plot, the angle is the direction of stretching, and the distance from the centre is the stiffness for a stretch in this direction with the strain across it held at zero, relative to the Young's modulus of the soft phase. We show one pattern with nearly isotropic stiffness and three patterns with strongly anisotropic stiffness, whose stiffest directions lie close to 0, 45 and 90 degrees to the $x$ axis. For each of these four cases, we took the 30 test patterns closest to it and show the one with the median prediction error among them.}\label{fig:ch_stiffness}
\end{figure}

A central decision in our approach is that JEPA does not predict stresses directly. Its predictions are the weights of a fixed and established architecture that is constrained by physics. No matter which weights JEPA predicts, the stress of the resulting CANN always follows from a strain energy, it does not depend on the observer, and energy and stress vanish in the undeformed state. These constraints cannot be violated, because they are properties of the architecture and not of the weights.

Together, the constraints are more than each of them alone: they turn every predicted CANN into a complete material law instead of a mere fit to the loading paths. Such a law is not limited to the loading paths: from it, we can also derive mechanical properties of the material that were not a training target themselves.

To illustrate what this allows in practice, we derive the stiffness at small strains from the strain energy of the predicted CANNs and compare it with the stiffness from the mechanical simulations. The stiffness is related to the training data, since it also connects stress and strain. But it was not a training target itself: the training compares stresses at finite stretches along a few loading paths, whereas the stiffness is the slope of the stress at zero strain, evaluated here for every direction of stretching. Figure~\ref{fig:ch_stiffness} shows it for four test patterns of the Cahn-Hilliard dataset: one that is nearly isotropic and three that are clearly anisotropic, with their stiffest directions close to 0, 45 and 90 degrees. For each of these four cases, we took the 30 test patterns closest to it and show the one with the median prediction error among them. In all four cases, the predicted CANN reproduces both how stiff the pattern is and in which direction it is stiffest. The same holds for the plate dataset, where the CANNs predicted by JEPA also reproduce the stiffness and its dependence on the direction. The effect is less pronounced there, however: the plates are less anisotropic than the Cahn-Hilliard patterns, and most of them are stiffest close to the $y$ axis, because the digits stand upright. We therefore show the corresponding figure for the plate dataset in the appendix (Fig.~\ref{fig:plate_stiffness}).

Figure~\ref{fig:stiffness_all}, also in the appendix, provides the statistics behind these examples: it compares the predicted with the simulated stiffness for all 13,949 test patterns of the Cahn-Hilliard dataset and all 800 synthetic test plates. The points lie close to the diagonal throughout: the stiffness averaged over all directions is typically off by less than one percent, and the stiffest direction by one to two degrees.

\subsection{How is the weight space of the predicted models structured?}\label{sec:results:weights}

\begin{figure}[t]
\centering
\includegraphics[width=\textwidth]{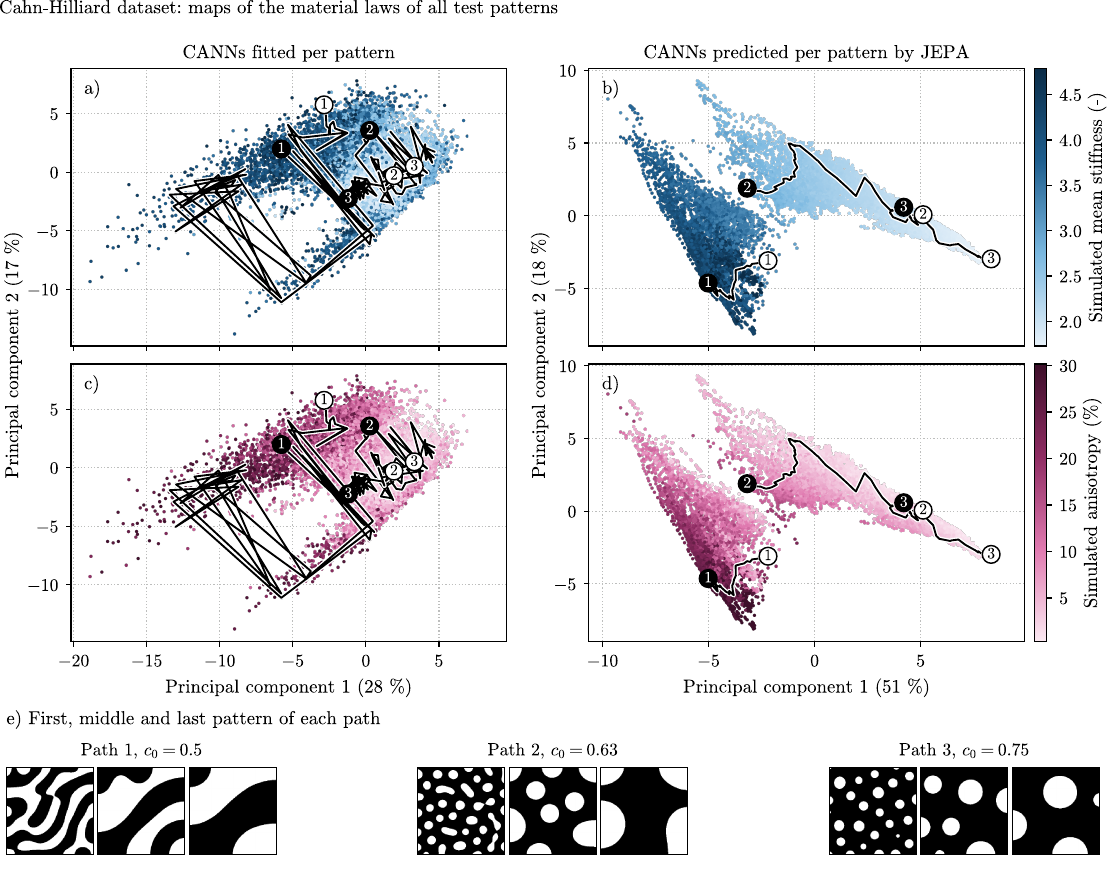}
\caption{Maps of the weights of the constitutive artificial neural networks (CANNs) of all 13,949 test patterns of the Cahn-Hilliard dataset, fitted and predicted. Each point is the CANN of one pattern, placed by the first two principal components of its 37 parameters. In panels~a) and~c), the CANNs are fitted to the simulated stresses of each pattern separately. In panels~b) and~d), their weights are predicted from the pattern image by the joint-embedding predictive architecture (JEPA). The colour shows the simulated stiffness averaged over all directions, relative to the Young's modulus of the soft phase, in panels~a) and~b), and the simulated anisotropy in panels~c) and~d). The black lines follow the snapshots of three phase separation simulations in time, one for each initial concentration $c_0$, from the white to the black circle. For each $c_0$, we show the test simulation whose path in panel~b) is the median one in terms of its length relative to the straight distance between its first and last snapshot. Panel~e) shows the first, middle and last pattern of each path.}\label{fig:ch_cann_space}
\end{figure}

We consider the weights of a CANN as a latent space, into which the head on top of the JEPA encoder predicts. This latent space is constrained by physics: every point in it is a material law that satisfies the constraints named above.

To understand how this latent space is structured, we take the predicted CANNs of all test patterns and compute the principal components of their weights. Figure~\ref{fig:ch_cann_space} shows the first two of them for the Cahn-Hilliard dataset and Figure~\ref{fig:plate_cann_space} in the appendix for the plate dataset. Each point represents the weights of the CANN of one test pattern and is coloured by a property of this pattern from the mechanical simulation: the stiffness averaged over all directions or the anisotropy, and for the plates also the material set. As a contrast, we show the same maps for the CANNs of the upper baseline, which were trained on each test pattern separately. For the Cahn-Hilliard dataset, we also follow three phase separation simulations through the maps, to see how the CANN changes while the pattern coarsens. We show one simulation for each initial concentration, namely the one whose path through the map of the predicted CANNs is the median one in terms of its length relative to the straight distance between its two ends.

For the Cahn-Hilliard dataset, the weights predicted by JEPA are clearly ordered (Fig.~\ref{fig:ch_cann_space}, see panels~b) and~d). The patterns with stripes and the patterns with spots form two separate groups, and within each group stiffness and anisotropy change gradually from one end to the other. The phase separation simulations draw continuous lines through this map: as a pattern coarsens step by step, its predicted CANN moves step by step as well. The fitted weights show none of this (Fig.~\ref{fig:ch_cann_space}, see panels~a) and~c). They form one diffuse cloud in which stiffness and anisotropy are only loosely ordered, and the same three simulations jump back and forth. The plate dataset has far fewer test samples, 800 plates instead of 13,949 patterns, so its maps are more sparsely filled. The picture is nevertheless the same (Fig.~\ref{fig:plate_cann_space}). The predicted weights lie on narrow bands along which the stiffness grows steadily, while the fitted weights again form diffuse clouds. Of the four material sets, one stands clearly apart in both maps and the other three overlap.

The contrast between the two maps shows that predicting the weights does more than replace the fit. The fitted CANNs are the more accurate ones, but their weights are not unique: many different sets of weights describe the stresses of a pattern almost equally well, and each fit ends in one of them. The head, in contrast, is a single network that produces the weights of all patterns, so that similar patterns receive similar weights. The predicted CANNs are therefore not a collection of separate fits but one ordered family of material laws, in which the position of a pattern reflects its mechanical properties.

\section{Discussion}\label{sec:discussion}

For heterogeneous materials, whose mechanical behavior is shaped by the pattern of their phases, a joint-embedding predictive architecture (JEPA) predicts the complete constitutive model from nothing but an image of this pattern. This constitutive model is a constitutive artificial neural network (CANN) whose weights are entirely predicted by JEPA. The CANN itself is never trained. Because its architecture has the laws of continuum mechanics built in, every predicted model is physically valid, whatever weights JEPA predicts: it is thermodynamically consistent and objective, its stress is symmetric, it respects the symmetry of the material, it is free of energy and stress in the undeformed state, and it cannot be compressed to zero volume. With this approach, we take up the idea of a hypernetwork: for any member of a group of heterogeneous materials, however its phases are arranged, a single forward pass of JEPA provides a suitable constitutive model, without any mechanical experiment on this specific pattern. In accuracy, the predicted CANNs come close to the limit of their architecture, which we determined with CANNs trained on the test data themselves (Section~\ref{sec:results:accuracy}). The embeddings that JEPA learns from the images are thus informative representations of the patterns, and the approach has proven useful for deriving the mechanical behavior of a material from its structure.

The approach also holds up in experiments. Trained on simulated plates only, the predicted CANNs reproduce the measured forces of real plates almost as well as a simulation of the plate pattern itself, which is the limit for every model that learns from simulations (Fig.~\ref{fig:plate_real}). The errors that remain could easily be removed by training the CANN on the measured curve with gradient descent, but we assume the harder case that no mechanical data of the pattern at hand are known. If such data were available, our approach could also serve as a warm start. We tested this on the real plates: adapting the predicted CANN to the first half of the experimentally measured force curve roughly halves the error at the end of the curve. A model that generalizes beyond one group of materials, to other phases and other types of pattern, is mainly a question of data: few datasets today pair the patterns of structures with mechanical data. For now, each of our models is therefore limited to the group of materials it was trained on.

With these results at hand, we return to the literature and compare our work with the most relevant studies from the introduction. Linka et al.~\cite{linka2021constitutive} and Flaschel et al.~\cite{flaschel2027neural} also make a CANN depend on information about the material. Linka et al. pass a few global parameters of the microstructure, such as the stiffness and shape of the inclusions, to the CANN as additional input, but still train its weights as usual. Flaschel et al. predict the weights of a CANN from the displacement fields and reaction forces of a mechanical test on the material. Their network thus receives the mechanical response of the very material it describes, so a specimen has to be made and tested first. Our encoder receives no mechanical information about the pattern and infers its behavior from the structure alone, so the model exists before any specimen is loaded. Zheng et al.~\cite{zheng2024hypercan} share our core idea: a hypernetwork predicts all weights of a constitutive network, which is never trained itself and fulfills basic physical constraints by construction. Their hypernetwork receives the connectivity and node positions of a truss lattice and learns from simulations of such lattices alone. Ours reads an image, with an encoder that was pretrained on images without any mechanical data. We share both with Wei and Chen~\cite{wei2024foundation,wei2025efficient}, whose masked autoencoder predicts the parameters of a deep material network from the image. These parameters are a compressed description of the structure, which becomes a constitutive model only together with models of the phases that have to be known. What we predict from the image is the constitutive model itself. None of these works combines an image as input, a pretrained encoder, a complete and physically valid constitutive model as output, and a validation on real experiments.

We see this work as a foundation to build on. The approach does not depend on the specific CANN: the weights of CANNs for inelastic behavior \cite{holthusen2024theory,abdolazizi2024viscoelastic} or for three-dimensional structures could be predicted in the same way. Images of structures are easy to obtain, so as a hypernetwork for constitutive models, JEPA could become far more general once more datasets pair images with mechanical data. The approach could even be used for inverse design: the whole chain from the image through the weights to the stress is differentiable, so the pattern that leads to a desired mechanical behavior can be searched for directly. In the end, general-purpose and specialized models do not have to compete: an encoder that understands structures in general can write a specialized, physics-constrained model for each material.

\newpage

\section*{Declarations}

\paragraph{Funding} Funded by the Deutsche Forschungsgemeinschaft (DFG, German Research Foundation) under Germany's Excellence Strategy EXC 3120/1 -- 533771286. Christian Cyron gratefully acknowledges support of the European Research Council (ERC) under the European Union's Horizon Europe research and innovation programme (grant agreement No 101167207 / MechVivo). This work was also supported by the Digital Twins of Complex Systems (DToCS) Platform at Helmholtz-Zentrum Hereon, which is jointly funded by the German Federal Government and the state governments of Schleswig-Holstein, Hamburg, Lower Saxony, and Brandenburg.

\paragraph{Competing interests} The authors have no competing interests to disclose.

\paragraph{Data and code availability} Code and data are made available upon request.

\paragraph{Author contributions} Marius Tacke conceived and designed the study, developed the methodology and software, curated the data, and carried out the investigation and formal analysis. He also prepared the visualizations and wrote the original draft. Matthias Busch contributed to the conceptualization and the visualization. Kian Abdolazizi contributed to the validation. Roland Aydin contributed to the conceptualization and supervised the work. Christian Cyron supervised the work and administered the project. All authors reviewed and edited the manuscript.

\newpage

\begin{appendices}

\section{Additional figures}\label{sec:appendix}

\begin{figure}[!ht]
\centering
\includegraphics[width=\textwidth]{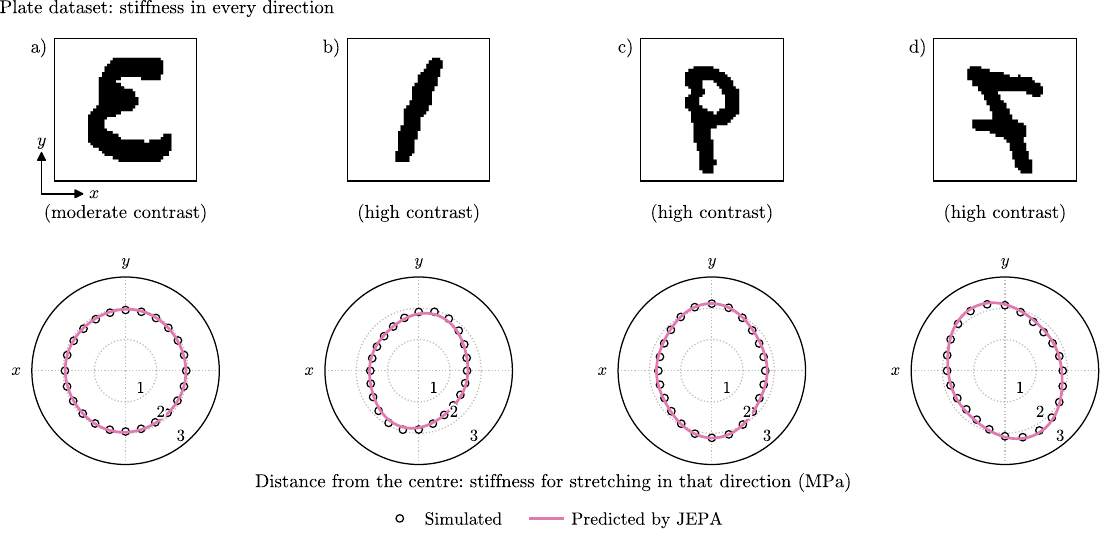}
\caption{Direction-dependent stiffness of four synthetic test plates of the plate dataset, derived from the predicted material law. The stiffness at small strains is derived from the strain energy of the constitutive artificial neural network (CANN) whose weights are predicted by the joint-embedding predictive architecture (JEPA), and compared with the stiffness from the mechanical simulations. In each polar plot, the angle is the direction of stretching, and the distance from the centre is the stiffness for a stretch in this direction with the in-plane strain across it held at zero. Markers show the simulated stiffness and lines the predicted stiffness. We show one plate with nearly isotropic stiffness and three plates with strongly anisotropic stiffness, whose stiffest directions lie close to 70, 90 and 110 degrees to the $x$ axis. Other directions hardly occur, because the digits stand upright and make most plates stiffest close to the $y$ axis. For the isotropic case, we took the 30 test plates closest to it and show the one with the median prediction error among them. For each anisotropic case, we did the same with the 10 closest plates among the 80 most anisotropic ones. The material pairing of each plate is given below its pattern.}\label{fig:plate_stiffness}
\end{figure}

\begin{figure}[!ht]
\centering
\includegraphics[width=\textwidth]{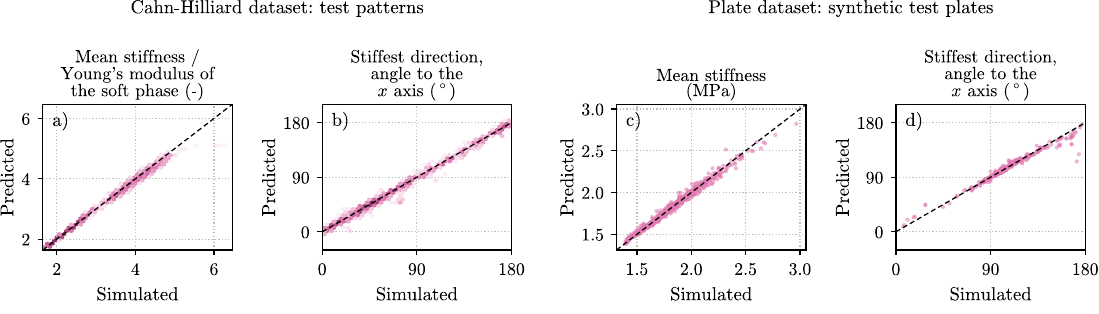}
\caption{Stiffness of all test patterns of both datasets, derived at small strains from the predicted material models, and compared with the stiffness from the mechanical simulation. The dashed lines mark perfect agreement. Panels~a) and~c) show the stiffness averaged over all directions, in panel~a) relative to the Young's modulus of the soft phase of the Cahn-Hilliard patterns. Panels~b) and~d) show the direction in which a pattern is stiffest. Panel~b) shows the 4,042 patterns whose stiffness clearly depends on the direction (anisotropy above 10\,\%). The plates are less anisotropic than the Cahn-Hilliard patterns, so panel~d) shows the 348 plates with an anisotropy above 5\,\%. Most of them are stiffest close to the $y$ axis, because the digits stand upright.}\label{fig:stiffness_all}
\end{figure}

\begin{figure}[!ht]
\centering
\includegraphics[width=\textwidth]{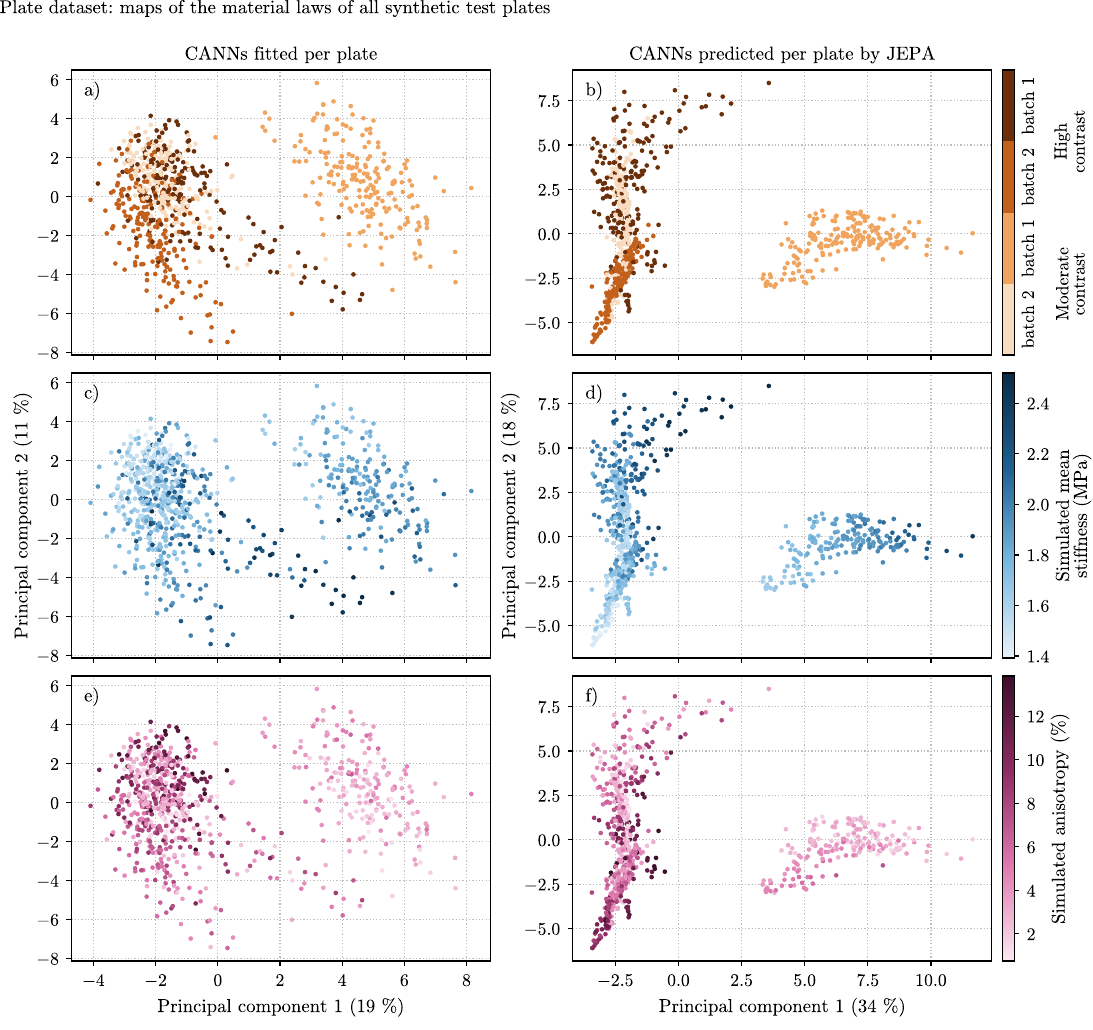}
\caption{Maps of the weights of the constitutive artificial neural networks (CANNs) of the 800 synthetic test plates of the plate dataset, fitted and predicted. Each point is the CANN of one plate, placed by the first two principal components of its 46 parameters. In panels~a), c) and~e), the CANNs are fitted to the simulated stresses of each plate separately. In panels~b), d) and~f), their weights are predicted from the pattern image by the joint-embedding predictive architecture (JEPA). The colour shows the material set in panels~a) and~b), the simulated stiffness averaged over all directions in panels~c) and~d), and the simulated anisotropy in panels~e) and~f).}\label{fig:plate_cann_space}
\end{figure}

\end{appendices}

\clearpage

\bibliographystyle{unsrt}
\bibliography{references}

\end{document}